\documentclass[11pt,a4paper]{article}
\usepackage[left=25mm,right=25mm,top=22mm,bottom=22mm]{geometry}
\usepackage{amsmath,amssymb,booktabs}
\usepackage[hidelinks]{hyperref}
\newcommand{\K}{\mathcal K}
\newcommand{\A}{\mathcal A}

\newcommand{\sy}{\operatorname{Sym}}
\newcommand{\odd}{\mathrm{odd}}
\newcommand{\corr}[1]{\langle #1\rangle_{\odd}}
\newcommand{\pos}[1]{\langle #1\rangle_{\odd}}
\newcommand{\jj}[2]{\corr{J^{\mu_1}J^{\mu_2}T^{#1#2}}}
\newcommand{\ttt}{\corr{T^{\mu_1\nu_1}T^{\mu_2\nu_2}T^{\mu_3\nu_3}}}

\title{\bfseries Testing parity-odd trace anomalies with conformal three-point functions}
\author{Claudio Corianò\(^{1,2,3}\) and Stefano Lionetti\(^{1,2}\)\\[5pt]
\small \(^{1}\)Dipartimento di Matematica e Fisica, Università del Salento,\\[-2pt]
\small and INFN Sezione di Lecce, Via Arnesano, 73100 Lecce, Italy\\
\small \(^{2}\)National Center for HPC, Big Data and Quantum Computing\\
\small \(^{3}\)CNR-Nanotec, Lecce, Italy}
\date{}
\hypersetup{pdftitle={Testing parity-odd trace anomalies with conformal three-point functions},pdfauthor={Claudio Corianò and Stefano Lionetti}}
\numberwithin{equation}{section}
\begin{document}
\maketitle
\vspace{-1.5em}
\begin{abstract}
	In four dimensions, the gauge and gravitational Pontryagin densities
	are candidate contributions to the parity-odd trace anomaly. We test
	their compatibility with conformal symmetry through the momentum-space
	correlators \(\langle JJT\rangle\) and \(\langle TTT\rangle\), retaining
	the contact terms that are invisible at separated points.
	For \(\langle JJT\rangle\), the longitudinal component of the special
	conformal Ward identity requires the gauge anomaly to vanish.
	For \(\langle TTT\rangle\), the gravitational anomaly contributes both to
	the trace and to the special conformal Ward identity. Consistency
	between these contributions requires the gravitational coefficient to
	vanish as well. Under the assumptions of our analysis, conformal
	three-point functions cannot support parity-odd trace
	anomalies.
\end{abstract}

\section{Introduction}
In a four-dimensional conformal field theory coupled to a background metric
\(g_{\mu\nu}\) and an Abelian gauge potential \(A_\mu\), the trace of the
stress tensor measures the response to a local change of scale. Under a Weyl
transformation \(\delta_\sigma g_{\mu\nu}=2\sigma g_{\mu\nu}\) at fixed
\(A_\mu\), the renormalized generating functional varies as
\(\delta_\sigma W_R=\int d^4x\,\sqrt{g}\,\sigma\,g_{\mu\nu}\langle T^{\mu\nu}\rangle\).
In the presence of these sources, the local trace anomaly can take the following
form~\cite{Capper:1974ic,Duff:2020dqb}
\begin{equation}\label{fulltrace}
	\begin{aligned}
		g_{\mu\nu}\langle T^{\mu\nu}\rangle
		={}& b_1 E_4+b_2 C_{\mu\nu\rho\sigma}C^{\mu\nu\rho\sigma}
		+b_3 \nabla^2 R+b_4 F_{\mu\nu}F^{\mu\nu}\\
		&+f_1\,\varepsilon^{\mu\nu\rho\sigma}
		R_{\alpha\beta\mu\nu}R^{\alpha\beta}{}_{\rho\sigma}
		+f_2\,\varepsilon^{\mu\nu\rho\sigma}F_{\mu\nu}F_{\rho\sigma}.
	\end{aligned}
\end{equation}
Here \(C_{\mu\nu\rho\sigma}\) is the Weyl tensor,
\(E_4=R_{\mu\nu\rho\sigma}R^{\mu\nu\rho\sigma}
-4R_{\mu\nu}R^{\mu\nu}+R^2\) is the Euler density,
\(\nabla^2\) is the covariant Laplacian and
\(F_{\mu\nu}=\partial_\mu A_\nu-\partial_\nu A_\mu\).
We use the contravariant Levi-Civita tensor with
\(\varepsilon^{0123}=+1/\sqrt{g}\), where \(g=\det g_{\mu\nu}\).
The Euler density and the square of the Weyl tensor give the type~A
and type~B parity-even gravitational anomalies, respectively, while a
finite local \(R^2\) counterterm shifts \(b_3\)~\cite{deser,duff}.

The two terms on the second line of Eq.~\eqref{fulltrace} are parity odd
and their integrals are topological. Two metric variations of the
gravitational Pontryagin term give the contribution proportional to \(f_1\)
in the trace of \(\langle TTT\rangle\), while two gauge variations of the
gauge Pontryagin term give the contribution proportional to \(f_2\) in the
trace of \(\langle JJT\rangle\). In this paper, we investigate whether these parity-odd traces are
compatible with the full conformal Ward identities of the corresponding
three-point functions.

\subsection{Parity-odd trace anomalies in the literature}

Dimensional analysis and covariance constrain the four-dimensional trace
anomaly to the form given in Eq.~\eqref{fulltrace}, as discussed by
Capper and Duff~\cite{Capper:1974ic,Duff:2020dqb}. These conditions
allow both parity-odd densities but leave their coefficients
undetermined. Nakayama constructed a holographic model in which the
gravitational Pontryagin density appears in the stress-tensor trace,
although the model raises concerns about unitarity~\cite{nakholo,nak30}.
He later showed how a Pontryagin term can contribute to the trace of
\(\langle TTT\rangle\) through contact terms at coincident
points~\cite{nak}. Related CP-violating anomalies have also been
studied in supersymmetric theories~\cite{nakagawa28,nakagawa29}.

In earlier work, Stanev classified the position-space three-point
functions of symmetric, traceless conserved currents~\cite{stanev}.
For three stress tensors, he excluded a parity-odd structure
at separated points. A local anomalous trace, however, has support
only at coincident points. Stanev's result therefore leaves open
whether \(\langle TTT\rangle\) can have a Pontryagin trace. We address
this question by retaining contact terms in the momentum-space Ward
identities.

\paragraph{Chiral fermions and regularization.}
The chiral matter content of the Standard Model motivates the study of a single Weyl fermion. Calculations in a gravitational background have reached different conclusions about its Pontryagin coefficient \(f_1\)~\cite{aff18}. An early perturbative calculation reported a nonzero parity-odd contribution to the trace~\cite{bonora}.
Subsequent studies examined the regularization of stress-tensor
correlators~\cite{bdp} and computed parity-odd terms by coupling the
fermions to an axial tensor source before taking the chiral
limit~\cite{axial,split}. For a real gravitational background, an
imaginary coefficient in Lorentzian signature raises a question about the
Hermiticity of the stress tensor. Bonora has discussed the ambiguities in identifying trace anomalies perturbatively~\cite{bonora24,elusive}, and have explored their implications for the chiral matter content of the Standard Model~\cite{bonorasm,bonora2026}. The arguments throughout this paper apply equally to real and complex anomaly coefficients.

Using Pauli--Villars regularization, Bastianelli and Martelli found that
the parity-odd trace anomaly of a Weyl fermion vanishes, \(f_1=0\)~\cite{bm}. Other analyses reached the same conclusion using
an axial gravitational background~\cite{bbax}, Hadamard subtraction~\cite{frobzahn16}, dimensional regularization
with the Breitenlohner--Maison prescription for chirality~\cite{aff} and
a path-integral treatment of the Weyl determinant~\cite{lqzpath}. A recent
Pauli--Villars calculation exhibited the cancellation of the parity-odd
terms directly in the regulated integrand~\cite{alvarez}. Comparing all of these results requires a common definition of the renormalized trace and a specification of the conservation identities in each prescription.

In a background gauge field, the divergence of the chiral current and the
trace of the stress tensor obey distinct Ward identities. An early perturbative study found that the mixed vector--axial correlator \(\langle J_V J_A T\rangle\) vanishes in an Abelian fermion theory, as required by charge conjugation~\cite{adcm}. This gives an explicit perturbative example of a vanishing parity-odd amplitude. Bastianelli and
Broccoli found a parity-even trace for a Weyl fermion in both Abelian and
non-Abelian backgrounds while accounting for the chiral current
anomaly~\cite{bb,bbnon}. However, using modified regularization prescriptions,
Liu reported parity-odd trace terms in both gauge and gravitational
backgrounds~\cite{liu}. 

More generally, dimensional regularization yields constraints excluding both parity-odd trace terms in theories
whose symmetries are compatible with dimensional regularization~\cite{lqz,lqzreview}.

\subsection{The correlator test}
To understand how a local trace anomaly enters a three-point function,
it is useful to work in momentum space. In this representation, the
local contribution to the trace is a polynomial in the external momenta
and the conformal Ward identities become differential equations in those
momenta. For scalar three-point functions, these equations can be solved
directly~\cite{cdms}. For correlators of currents and stress tensors, a
standard approach is to decompose the transverse-traceless part into
tensor structures with scalar form factors. The projected conformal Ward
identities constrain these form factors, while the conservation and trace
identities determine the remaining terms~\cite{bmsmethod,bms,bms38}.

In \cite{clm}, we used this approach to study parity-odd trace
anomalies in \(\langle JJT\rangle\) and \(\langle TTT\rangle\).
For \(\langle JJT\rangle\), we found that all parity-odd
transverse-traceless form factors vanish. In the absence of a trace
anomaly, the full parity-odd correlator therefore vanishes as well.
If a gauge Pontryagin term is included in the trace, the resulting identity gives rise to a pole in $p_3^2$, where $p_3$ is the stress-tensor momentum.
This contribution satisfies the projected
special conformal Ward identities. Whether it also satisfies the full special conformal Ward identity is the question we address in Sec.~\ref{sec:jjt}; this provides an important test of the consistency of a parity-odd trace anomaly in this correlator.

For \(\langle TTT\rangle\), the gravitational Pontryagin term plays
two roles: it contributes to the trace and, through its metric
dependence, also supplies a source for the special conformal Ward
identity~\cite{clm}. In Sec.~\ref{sec:ttt}, we examine whether these
two contributions are consistent with one another when the contact
terms from metric differentiation are included~\cite{cmm}.

\paragraph{Conventions and sources.}
We obtain connected correlators by differentiating the renormalized
Euclidean generating functional \(W_R[g,A]=\log Z_R[g,A]\) with respect
to the background metric \(g_{\mu\nu}\) and the Abelian gauge potential
\(A_\mu\). These sources couple to the symmetric stress tensor
\(T^{\mu\nu}\) and the current \(J^\mu\), respectively, with the
normalizations
\begin{equation}\label{sources}
	\langle T^{\mu\nu}\rangle_{g,A}
	=\frac{2}{\sqrt g}\frac{\delta W_R}{\delta g_{\mu\nu}},
	\qquad
	\langle J^\mu\rangle_{g,A}
	=\frac{1}{\sqrt g}\frac{\delta W_R}{\delta A_\mu}.
\end{equation}
To obtain flat-space correlators, we take all source derivatives before
setting \(g_{\mu\nu}=\delta_{\mu\nu}\) and \(A_\mu=0\). We denote the parity-odd part of a correlator by the subscript \(\odd\).

We use the Fourier kernel \(e^{-ip\cdot x}\) and take all momenta as
incoming. We write momentum-space correlators with the overall
momentum-conservation delta function factored out. For three-point
functions, we take \(p_1\) and \(p_2\) as independent and set
\(p_3=-p_1-p_2\).
For a two-point function, only one independent momentum is available.
No combination of this momentum, the metric and the Levi-Civita tensor
has the parity and index symmetries required for
\(\langle JJ\rangle_{\odd}\) or \(\langle TT\rangle_{\odd}\).
Both correlators therefore vanish. 
Lastly, in the parity-odd trace densities \(F\widetilde F\) and
\(R\widetilde R\), a tilde denotes the Hodge dual on an antisymmetric
index pair of \(F_{\mu\nu}\) or \(R_{\mu\nu\rho\sigma}\), respectively.

\section{Can \texorpdfstring{\( \corr{JJT} \)}{JJT} support a trace anomaly?}\label{sec:jjt}
The coefficient \(f_2\) governs the parity-odd contribution to the
stress-tensor trace in a background gauge field. Taking two functional
derivatives of the trace Ward identity \eqref{fulltrace} with respect to the gauge
potential and then setting the sources to their flat-space values
yields the parity-odd trace of \(\langle JJT\rangle\). Although this
identity fixes the tensor structure of the trace, it leaves \(f_2\)
undetermined. In this section, we examine the full three-point function to
determine whether a nonzero \(f_2\) is compatible with conservation
and the conformal Ward identities.

\subsection{Ward identities}
Consider the correlator
\(\corr{J^{\mu_1}(p_1)J^{\mu_2}(p_2)T^{\mu_3\nu_3}(p_3)}\).
Bose symmetry implies invariance under the exchange of the two current
insertions, \((p_1,\mu_1)\leftrightarrow(p_2,\mu_2)\). The stress tensor
is symmetric under \(\mu_3\leftrightarrow\nu_3\). We take \(p_1\) and
\(p_2\) as independent momenta and use momentum conservation to eliminate
the stress-tensor momentum, \(p_3=-p_1-p_2\). For \(i=1,2\), we write
\(\partial_i^\lambda=\partial/\partial p_{i\lambda}\) and
\(\partial_i^2=\partial_{i\lambda}\partial_i^\lambda\).

\paragraph{Conservation and trace.}
Gauge invariance enforces conservation at both current insertions. At the stress-tensor insertion, the diffeomorphism Ward identity reduces to conservation because its contact terms are proportional to the parity-odd two-current correlator, which vanishes. We thus obtain
\begin{align}
 p_{1\mu_1}\jj{\mu_3}{\nu_3}&=0,\qquad
 p_{2\mu_2}\jj{\mu_3}{\nu_3}=0,\nonumber\\
 p_{3\mu_3}\jj{\mu_3}{\nu_3}&=0 . \label{consjj}
\end{align}
In Eq.~\eqref{fulltrace}, the odd gauge term is proportional to \(\varepsilon^{\mu\nu\rho\sigma}F_{\mu\nu}F_{\rho\sigma}\). Antisymmetry gives a factor of four when both field strengths are expressed in terms of derivatives of \(A_\mu\). The two gauge variations then give equal contributions. With our Fourier convention, their sum yields
\begin{equation}
 \corr{J^{\mu_1}(p_1)J^{\mu_2}(p_2)T^\lambda{}_\lambda(p_3)}
     =8f_2\,\varepsilon^{p_1p_2\mu_1\mu_2},
 \label{gauge}
\end{equation}
where \(\varepsilon^{p_1p_2\mu_1\mu_2}\equiv p_{1\alpha}p_{2\beta}\varepsilon^{\alpha\beta\mu_1\mu_2}\). 
The two independent momenta thus enter the trace through an antisymmetric contraction, which makes both current conservation laws manifest.

\paragraph{Rotational covariance.}
In Euclidean signature, the Lorentz Ward identity expresses the
covariance of the correlator under simultaneous rotations of the
independent momenta \(p_1,p_2\) and the tensor indices of all three
insertions. It reads
\begin{equation}\label{rotwardjj}
 \left[
 \sum_{i=1}^{2}\left(p_i^\kappa\partial_i^\alpha
                     -p_i^\alpha\partial_i^\kappa\right)
 +\sum_{i=1}^{3}\Sigma_i^{\kappa\alpha}
 \right]\jj{\mu_3}{\nu_3}=0 .
\end{equation}
Here \(\Sigma_i^{\kappa\alpha}\) acts on the indices of insertion \(i\).
On a current, \((\Sigma^{\kappa\alpha}J)^\mu
=\delta^{\kappa\mu}J^\alpha-\delta^{\alpha\mu}J^\kappa\);
on the stress tensor it acts on each index in turn.

\paragraph{Dilatations and special conformal transformations.}
It is useful to start in coordinate space, where the anomalous terms
in the conformal Ward identities follow directly from the trace
density. For the gauge Pontryagin term, this density is
\(\widetilde{\mathcal A}(x)
=f_2\sqrt{g}\,\varepsilon^{\alpha\beta\rho\sigma}
F_{\alpha\beta}F_{\rho\sigma}\).
Two derivatives with respect to the gauge potential and one with
respect to the metric give its contribution to the conformal Ward identities
for \(\langle JJT\rangle\).

Let \(x_1,x_2\) denote the positions of the currents and \(x_3\) the
position of the stress tensor. We denote by \(\K_{x_i}^{\kappa}\) the
coordinate-space generator of special conformal transformations in
the \(\kappa\) direction acting on the insertion at \(x_i\). Its action
depends on the position, scaling dimension and spin of that insertion,
as given explicitly in~\cite{clm}. The dilatation and special
conformal Ward identities read
\begin{align}
	\sum_{i=1}^{3}\bigl(x_i\cdot\partial_{x_i}+\Delta_i\bigr)
	\jj{\mu_3}{\nu_3}
	&=
	2\int d^4x\,
	\left.
	\frac{\delta^3\widetilde{\mathcal A}(x)}
	{\delta A_{\mu_1}(x_1)\,\delta A_{\mu_2}(x_2)\,
		\delta g_{\mu_3\nu_3}(x_3)}
	\right|_0 ,
	\label{diljj_position}\\
	\sum_{i=1}^{3}\K_{x_i}^{\kappa}\jj{\mu_3}{\nu_3}
	&=
	4\int d^4x\,x^\kappa
	\left.
	\frac{\delta^3\widetilde{\mathcal A}(x)}
	{\delta A_{\mu_1}(x_1)\,\delta A_{\mu_2}(x_2)\,
		\delta g_{\mu_3\nu_3}(x_3)}
	\right|_0 .
	\label{scjj_position}
\end{align}
Here \(\vert_0\) denotes evaluation at \(g_{\mu\nu}=\delta_{\mu\nu}\)
and \(A_\mu=0\) after differentiation.
For dilatations, the integral of \(\widetilde{\mathcal A}\) is
topological, so its variation under compactly supported changes of the
sources vanishes. For special conformal transformations, the weight
\(x^\kappa\) prevents us from using the same argument. In this case,
the metric derivative associated with the stress-tensor insertion is
essential. At fixed \(A_\mu\), both \(F_{\mu\nu}\) and \(\sqrt{g}\,\varepsilon^{\alpha\beta\rho\sigma}\) are independent
of the metric. The metric derivative of \(\widetilde{\mathcal A}(x)\)
therefore vanishes pointwise. Therefore, both conformal Ward identities are thus
homogeneous, even for a trial \(f_2\ne 0\).

We now Fourier transform and set \(p_3=-p_1-p_2\). In four dimensions,
the currents have scaling dimensions \(\Delta_1=\Delta_2=3\), and the
stress tensor has scaling dimension \(\Delta_3=4\). With the overall
momentum-conservation delta function factored out, the correlator has
degree \(\Delta_1+\Delta_2+\Delta_3-2d=2\). The dilatation identity
becomes
\begin{equation}\label{diljj}
	\left(p_1\cdot\partial_1+p_2\cdot\partial_2-2\right)
	\jj{\mu_3}{\nu_3}=0 .
\end{equation}
In the same variables, the full special conformal Ward identity reads
\begin{equation}\label{WIjj}
	\begin{aligned}
		0={}&\sum_{i=1}^{2}
		\left(p_i^\kappa\partial_i^2
		-2p_i^\lambda\partial_{i\lambda}\partial_i^\kappa
		-2\partial_i^\kappa\right)\jj{\mu_3}{\nu_3}\\
		&+2\delta^{\kappa\mu_1}\partial_{1\lambda}
		\corr{J^\lambda J^{\mu_2}T^{\mu_3\nu_3}}
		-2\partial_1^{\mu_1}
		\corr{J^\kappa J^{\mu_2}T^{\mu_3\nu_3}}\\
		&+2\delta^{\kappa\mu_2}\partial_{2\lambda}
		\corr{J^{\mu_1}J^\lambda T^{\mu_3\nu_3}}
		-2\partial_2^{\mu_2}
		\corr{J^{\mu_1}J^\kappa T^{\mu_3\nu_3}} .
	\end{aligned}
\end{equation}

\subsection{Excluding a parity-odd trace}
We denote the full momentum-space special conformal generator by
\(\K^\kappa\). In~\cite{clm}, we solved the transverse-traceless
projection of the conformal Ward identities~\eqref{diljj} and~\eqref{WIjj},
following a standard approach used for parity-even correlators
\cite{bmsmethod,bms}. Here we examine the longitudinal component of the
special conformal Ward identity, which allows us to test whether a
parity-odd trace anomaly in \(\langle JJT\rangle\) is compatible with
the full conformal constraints.
We first apply \(\K^\kappa\) to the correlator and then contract the
result with the stress-tensor momentum \(p_{3}\). Since
stress-tensor conservation gives \(p_{3\alpha}\jj{\alpha}{\nu_3}=0\),
we can write the longitudinal component of Eq.~\eqref{WIjj} as
\begin{equation}\label{contract}
	0 = p_{3\alpha}\K^\kappa\jj{\alpha}{\nu_3}
	= [p_{3\alpha},\K^\kappa]\,\jj{\alpha}{\nu_3}
	= \sum_{i=1}^{2}[\K^\kappa,p_{i\alpha}]\,\jj{\alpha}{\nu_3},
\end{equation}
where the last equality follows from momentum conservation.
Evaluating the commutator using the explicit form of \(\K^\kappa\)
in Eq.~\eqref{WIjj}, we find
\begin{align}
 \tfrac12[\K^\kappa,p_{i}^\alpha]
 &=p_i^\kappa\partial_i^\alpha-p_i^\alpha\partial_i^\kappa+\Sigma_i^{\kappa\alpha}
 -\delta^{\kappa\alpha}(1+p_i\cdot\partial_i).
 \label{commutator}
\end{align}
After summing Eq.~\eqref{commutator} over the two currents, we use the
rotational Ward identity~\eqref{rotwardjj} to replace the sum of their
orbital and spin generators by \(-\Sigma_3^{\kappa\alpha}\). In four dimensions,
the spin generator acting on the symmetric stress tensor satisfies
\begin{align}
	\delta_{\alpha\beta}(\Sigma_3^{\kappa\alpha}T)^{\beta\nu_3}
	&=-4T^{\kappa\nu_3}+\delta^{\kappa\nu_3}\delta_{\alpha\beta}T^{\alpha\beta} .
	\label{rotation}
\end{align}
Combining all the contributions, we obtain
\begin{equation}
	\begin{aligned}
		0=p_{3\alpha}&\K^\kappa\jj{\alpha}{\nu_3}
		=\\&
		\left[4-2\left(p_1\cdot\partial_1+p_2\cdot\partial_2\right)\right]
		\jj{\kappa}{\nu_3}
		-2\delta^{\kappa\nu_3}\delta_{\alpha\beta}\jj{\alpha}{\beta}.
	\end{aligned}
\end{equation}
The dilatation Ward identity~\eqref{diljj} then ensures that 
the first term on the
right-hand side vanishes, leaving only the contribution proportional to
the stress-tensor trace
\begin{equation}
 \boxed{0=p_{3\alpha}\K^\kappa\jj{\alpha}{\nu_3}
 =-2\delta^{\kappa\nu_3}\delta_{\alpha\beta}\corr{J^{\mu_1}J^{\mu_2}T^{\alpha\beta}}.}
 \label{keyjj}
\end{equation}
This result sets the parity-odd trace of \(\langle JJT\rangle\)
to zero. By Eq.~\eqref{gauge}, this requires \(f_2=0\) and thus excludes
a gauge Pontryagin term in the trace. Moreover, together with the absence of
parity-odd transverse-traceless form factors established in~\cite{clm},
this implies that the full parity-odd \(\langle JJT\rangle\) always vanishes in a CFT.
Note that the same argument also applies in position space. Taking the divergence at
the stress-tensor insertion after applying the special conformal
generator gives
\begin{equation}\label{positionjj}
	0={\partial_{x_3}}_{\alpha}\K_x^\kappa
	\pos{J^{\mu_1}J^{\mu_2}T^{\alpha\nu_3}}
	= 2\delta^{\kappa\nu_3}\delta_{\alpha\beta}
	\pos{J^{\mu_1}J^{\mu_2}T^{\alpha\beta}}.
\end{equation}

\paragraph{The parity-even case.}
To see why the parity-even trace anomaly is compatible with the
conformal Ward identities, consider first the divergence of
\(\langle JJT\rangle\) at the stress-tensor insertion. In a background
gauge field, the diffeomorphism Ward identity reads
\(\nabla_\mu\langle T^\mu{}_\nu\rangle
=F_{\nu\mu}\langle J^\mu\rangle\).
Differentiating twice with respect to the gauge potential and then
setting \(A_\mu=0\) gives contact terms in which one derivative acts
on \(F_{\nu\mu}\) and the other on \(\langle J^\mu\rangle\).
These terms involve the current two-point function
\(\langle JJ\rangle\), which is generally nonzero in the parity-even
sector.
Moreover, the parity-even anomaly also enters the special conformal Ward
identity. The density \(b_4\sqrt{g}\,F_{\mu\nu}F^{\mu\nu}\) depends on
the metric through both the volume element and the raised indices.
Differentiating this density once with respect to the metric and twice
with respect to the gauge potential therefore gives a source for the
special conformal Ward identity. Together, this source and the contact
terms in the divergence are consistent with a nonzero parity-even
trace~\cite{bms}.

In the parity-odd sector, the divergence of \(\langle JJT\rangle\) at
the stress-tensor insertion contains no contact terms. The special
conformal Ward identity has no anomalous source, and its longitudinal
projection requires \(f_2=0\), as shown above. This result assumes
stress-tensor conservation. A diffeomorphism anomaly would change the
conservation equation and could therefore affect the result.

\section{Can \texorpdfstring{\( \corr{TTT} \)}{TTT} support a trace anomaly?}\label{sec:ttt}
The coefficient \(f_1\) governs the contribution of the gravitational
Pontryagin density to the stress-tensor trace. Taking two functional
derivatives of the trace Ward identity with respect to the metric and
then evaluating the result in flat space yields the parity-odd trace
of \(\langle TTT\rangle\). The metric dependence of the Pontryagin
density also gives rise to a source in the special conformal Ward
identity. In this section, we examine whether the trace prescribed by \(f_1\)
is consistent with such conformal Ward identity.
\subsection{Ward identities}
We now consider the \(\corr{T^{\mu_1\nu_1}(p_1)T^{\mu_2\nu_2}(p_2)T^{\mu_3\nu_3}(p_3)}\) correlator. Each index pair is symmetric, and Bose symmetry exchanges any two complete insertions, including their momenta.

\paragraph{Conservation and trace.}
In the parity-odd sector the two-point contact sources in the diffeomorphism identities vanish. Conservation therefore holds separately on each leg
\begin{equation}\label{consttt}
\begin{aligned}
 p_{1\mu_1}\ttt&=0,\\
 p_{2\mu_2}\ttt&=0,\\
 p_{3\mu_3}\ttt&=0.
\end{aligned}
\end{equation}
Let \(f_1\) be the coefficient of the gravitational Pontryagin trace anomaly. In the normalization of~\cite{clm}, the three single traces are
\begin{equation}\label{pol}
\begin{aligned}
 \delta_{\mu_1\nu_1}\ttt&=f_1\,S^{\mu_2\nu_2,\mu_3\nu_3}(p_2,p_3),\\
 \delta_{\mu_2\nu_2}\ttt&=f_1\,S^{\mu_1\nu_1,\mu_3\nu_3}(p_1,p_3),\\
 \delta_{\mu_3\nu_3}\ttt&=f_1\,S^{\mu_1\nu_1,\mu_2\nu_2}(p_1,p_2).
\end{aligned}
\end{equation}
For any two untraced legs \(i,j\), the Pontryagin trace polynomial is
\begin{equation}\label{S}
 S^{\mu_i\nu_i,\mu_j\nu_j}(p_i,p_j)
 =-4\,\sy_{\mu_i\nu_i}\sy_{\mu_j\nu_j}
 \left\{\varepsilon^{\nu_i\nu_jp_{i}p_{j}}
 [(p_i\cdot p_j)\delta^{\mu_i\mu_j}-p_i^{\mu_j}p_j^{\mu_i}]\right\}.
\end{equation}
The symmetrizations are unnormalized sums. Contracting either free pair in \(S\) gives zero by antisymmetry of \(\varepsilon\), so every double trace of the correlator vanishes. 

\paragraph{Dilatations and special conformal transformations.}
As in the gauge channel, the dilatation identity probes an unweighted topological integral, now \(\int d^4x\,\sqrt g\,R\widetilde R\). Its metric variations vanish for compactly supported perturbations about flat space, even for a trial \(f_1\ne0\). The dilatation equation is therefore homogeneous, with degree \(3d-2d=4\)
\begin{equation}
 (p_1\cdot\partial_1+p_2\cdot\partial_2-4)\ttt=0 .
 \label{dilttt}
\end{equation}
The special conformal transformation weights the gravitational density by \(2x^\kappa\). This first position moment has a nonzero third metric variation: a trial Pontryagin trace therefore gives an anomalous special conformal Ward identity for \(\langle TTT\rangle\)~\cite{clm,ms}. With \(\Delta_T=d=4\), the equation is
\begin{equation}\label{fullttt}
\begin{aligned}
\A_p^{\kappa;\mu_1\nu_1,\mu_2\nu_2,\mu_3\nu_3}
={}&\big[p_1^\kappa\partial_1^2-2p_1^\lambda\partial_{1\lambda}\partial_1^\kappa+p_2^\kappa\partial_2^2-2p_2^\lambda\partial_{2\lambda}\partial_2^\kappa\big]\ttt\\
&+2\delta^{\kappa\mu_1}\partial_{1\lambda}\corr{T^{\lambda\nu_1}T^{\mu_2\nu_2}T^{\mu_3\nu_3}}
 -2\partial_1^{\mu_1}\corr{T^{\kappa\nu_1}T^{\mu_2\nu_2}T^{\mu_3\nu_3}}\\
&+2\delta^{\kappa\nu_1}\partial_{1\lambda}\corr{T^{\mu_1\lambda}T^{\mu_2\nu_2}T^{\mu_3\nu_3}}
 -2\partial_1^{\nu_1}\corr{T^{\mu_1\kappa}T^{\mu_2\nu_2}T^{\mu_3\nu_3}}\\
&+2\delta^{\kappa\mu_2}\partial_{2\lambda}\corr{T^{\mu_1\nu_1}T^{\lambda\nu_2}T^{\mu_3\nu_3}}
 -2\partial_2^{\mu_2}\corr{T^{\mu_1\nu_1}T^{\kappa\nu_2}T^{\mu_3\nu_3}}\\
&+2\delta^{\kappa\nu_2}\partial_{2\lambda}\corr{T^{\mu_1\nu_1}T^{\mu_2\lambda}T^{\mu_3\nu_3}}
 -2\partial_2^{\nu_2}\corr{T^{\mu_1\nu_1}T^{\mu_2\kappa}T^{\mu_3\nu_3}} .
\end{aligned}
\end{equation}
In momentum space, the anomalous source in the special conformal Ward
identity reads~\cite{clm}
\begin{equation}
	\mathcal A_p^{\kappa;\mu_1\nu_1,\mu_2\nu_2,\mu_3\nu_3}
	=
	-16 f_1
	\left.
	\frac{\partial}{\partial p_{3\kappa}}
	\bigl[\sqrt{g}\,\varepsilon RR\bigr]^{
		\mu_1\nu_1,\mu_2\nu_2,\mu_3\nu_3}(p_1,p_2,p_3)
	\right|_{p_3=-p_1-p_2}.
\end{equation}
The bracket denotes the Fourier transform of the third metric variation
of the local Pontryagin density, evaluated in flat space with the overall
momentum-conservation delta function removed. The momentum derivative
comes from the weight \(x^\kappa\) in the position-space identity.
We take it at fixed \(p_1,p_2\) before setting \(p_3=-p_1-p_2\).

\subsection{Excluding a parity-odd trace}

We now show that a gravitational Pontryagin term in the trace of
\(\corr{TTT}\) is incompatible with the special conformal Ward identity of the correlator.
We take the trace of Eq.~\eqref{fullttt} at the third stress-tensor
insertion. Since \(\K^\kappa\) differentiates only with respect to
\(p_1\) and \(p_2\) and acts only on the tensor indices of the first
two insertions, it commutes with the contraction by
\(\delta_{\mu_3\nu_3}\). Using the trace identity~\eqref{pol}, we obtain
\begin{equation}\label{comparettt}
	\underbrace{\delta_{\mu_3\nu_3}
		\A_p^{\kappa;\mu_1\nu_1,\mu_2\nu_2,\mu_3\nu_3}}
	_{\text{trace of the conformal source}} =
	\underbrace{f_1\,\K^\kappa S^{\mu_1\nu_1,\mu_2\nu_2}(p_1,p_2)}
	_{\text{conformal variation of the trace}}.
\end{equation}
The right-hand side vanishes for arbitrary \(p_1\) and \(p_2\).
This can be proven directly by applying \(\K^\kappa\) to the polynomial \(S\) in Eq.~\eqref{S}. On the left-hand side, tracing the source leaves contact
terms proportional to \(f_1\) whose sum is nonzero for generic
momenta. Since equation~\eqref{comparettt} must hold
for all momenta, this requires \(f_1=0\). We will present
the detailed calculation in a subsequent article.

\section{Conclusions}

The gauge and gravitational Pontryagin densities are both candidates
for a parity-odd trace anomaly in four dimensions. We have examined
whether these terms are compatible with the full conformal Ward
identities for \(\langle JJT\rangle\) and \(\langle TTT\rangle\).
In momentum space, the proposed anomalies contribute polynomials in
the external momenta to the trace equations. These polynomials encode
local contributions that are invisible at separated points in coordinate space.

For \(\langle JJT\rangle\), the transverse-traceless equations studied
in~\cite{clm} allow a pole associated with a parity-odd trace. Here we
have examined the longitudinal component of the special conformal Ward
identity. This additional constraint requires \(f_2=0\) and excludes
the pole. Since the parity-odd transverse-traceless form factors also
vanish~\cite{clm}, the full parity-odd correlator is zero in CFT.
For \(\langle TTT\rangle\), the gravitational Pontryagin term contributes
both to the stress-tensor trace and to the source of the special
conformal Ward identity. We have shown that consistency between these
two contributions requires \(f_1=0\).

These results provide a way to test proposed parity-odd trace anomalies
in four-dimensional CFTs without choosing a particular model or
regularization scheme. In an explicit calculation, the proposed trace
must satisfy the conservation and conformal Ward identities of the same
correlator. In a subsequent article, we will return to
\(\langle TTT\rangle\) in momentum space, present the detailed
derivation of the traced conformal source and examine whether the
transverse-traceless part admits a parity-odd contribution.

\paragraph{Acknowledgements.} This work is supported by INFN, Iniziativa Specifica QGSKY.

\end{document}